\documentclass[conference,a4paper]{IEEEtran}
\IEEEoverridecommandlockouts
\usepackage{cite}
\usepackage{amsmath,amssymb,amsfonts}
\usepackage{graphicx}
\usepackage{xcolor}
\usepackage{booktabs}
\usepackage{multirow}
\usepackage{makecell}
\usepackage[hidelinks,pdfauthor={Esteban Pesnel, Julien Le Tanou, Michael Ropert, Aline Roumy, Thomas Maugey},pdftitle={LoResNet: Light Codec-Aware Downscaling via Latent Distillation for Real-Time ABR Streaming},pdfsubject={Learned downscaling for adaptive bitrate video streaming},pdfkeywords={LoResNet, learned downscaling, adaptive bitrate streaming, video compression, knowledge distillation}]{hyperref}

\def\BibTeX{{\rm B\kern-.05em{\sc i\kern-.025em b}\kern-.08em
    T\kern-.1667em\lower.7ex\hbox{E}\kern-.125emX}}

\begin{document}

\title{LoResNet: Light Codec-Aware Downscaling via Latent Distillation for Real-Time ABR Streaming}




\author{
\IEEEauthorblockN{
Esteban Pesnel\IEEEauthorrefmark{1},
Julien Le Tanou\IEEEauthorrefmark{1},
Michael Ropert\IEEEauthorrefmark{1},
Aline Roumy\IEEEauthorrefmark{2},
Thomas Maugey\IEEEauthorrefmark{2}
}
\IEEEauthorblockA{
\IEEEauthorrefmark{1}MediaKind, Rennes, France -
\{esteban.pesnel, julien.letanou, michael.ropert\}@mediakind.com
}
\IEEEauthorblockA{
\IEEEauthorrefmark{2}INRIA, Rennes, France -
\{aline.roumy, thomas.maugey\}@inria.fr
}
}

\newcommand{\std}{\mathrm{std}}
\newcommand{\kd}{\mathrm{KD}}
\newcommand{\lat}{\mathrm{lat}}
\newcommand{\rec}{\mathrm{rec}}
\newcommand{\te}{\mathrm{T}}
\newcommand{\total}{\mathrm{total}}

\maketitle

\begin{abstract}
Neural pre-processing can substantially improve the rate-distortion efficiency of
Adaptive Bitrate (ABR) video streaming, but existing solutions either require
non-standard client-side filters or are too complex for real-time deployment on CPU.
In this context, we propose LoResNet, a lightweight learned downscaler architecture
paired with a standard, fixed bicubic upsampler.
Codec-awareness is learned once by a high-capacity teacher trained through the codec via a state-of-the-art surrogate gradient. We find that this
knowledge transfers to lightweight architectures by distilling in the
\emph{latent} (pre-codec) domain, removing the codec from student training
and enabling fast, exact-gradient learning that preserves the teacher's
gains. This enables an efficient architecture sweep, yielding non-dominated configurations in the (FLOPs, BD-Rate) space and three deployment-ready models: LoResNet-\textit{fast}, \textit{medium}, and \textit{slow}, spanning an order of magnitude in complexity.
The \textit{fast} point requires only 1.48\,GFLOPs, up to 403$\times$ fewer
operations than the ProgDownLite teacher, and processes 1080p at 165\,fps on a
CPU (up to $\sim$10$\times$ faster than the teacher), while still delivering
consistent BD-Rate gains over Lanczos across x264, x265 and VVenC, up to
$-8.77\%$ in PSNR and $-18.45\%$ in VMAF.
\end{abstract}

\section{Introduction}

Video streaming represents more than 70\% of global Internet traffic~\cite{ericsson}
and is predominantly delivered through Adaptive Bitrate (ABR) streaming. In
current ABR systems, a source sequence is converted into multiple spatial
resolutions: each representation is generated by downscaling the original content,
encoded using a standard video codec, and finally reconstructed at the client
side using a conventional upscaling operator. This pipeline relies on a
fundamental assumption: the rescaling operation and the compression stage are
designed independently. However, the downscaled or \textit{latent} representation directly defines
the signal presented to the codec, making the downscaler itself an important
degree of freedom for rate-distortion optimization.

Recent learning-based approaches improve the compression efficiency of standard
codecs by optimizing the input representation~\cite{pesnel2025scaled, ByteDance, Shangai}.
Fully learned pipelines jointly optimize pre-processing and post-processing \cite{Google2024, CNN-RD, yang2023self, AIDN,tian2021self, khan2025perceptual} or replace
the codec with neural compression~\cite{Coolchic, Balle-ICLR-2017, DCVC}, but remain
difficult to deploy at ABR scale due to client-side complexity. A more pragmatic
direction keeps the client-side upscaler fixed and standard, optimizing only the
server-side downscaler; this preserves codec and client compatibility but shifts the
burden onto the downscaler design itself. Yet existing neural downscalers paired with
standard upsampling rely on relatively deep architectures~\cite{CNN-CR, Chen2024},
making live integration difficult. The goal is therefore not only to improve
rate-distortion performance, but to achieve it under strict computational constraints.

\begin{figure}[t]
  \centering
  \includegraphics[width=\linewidth]{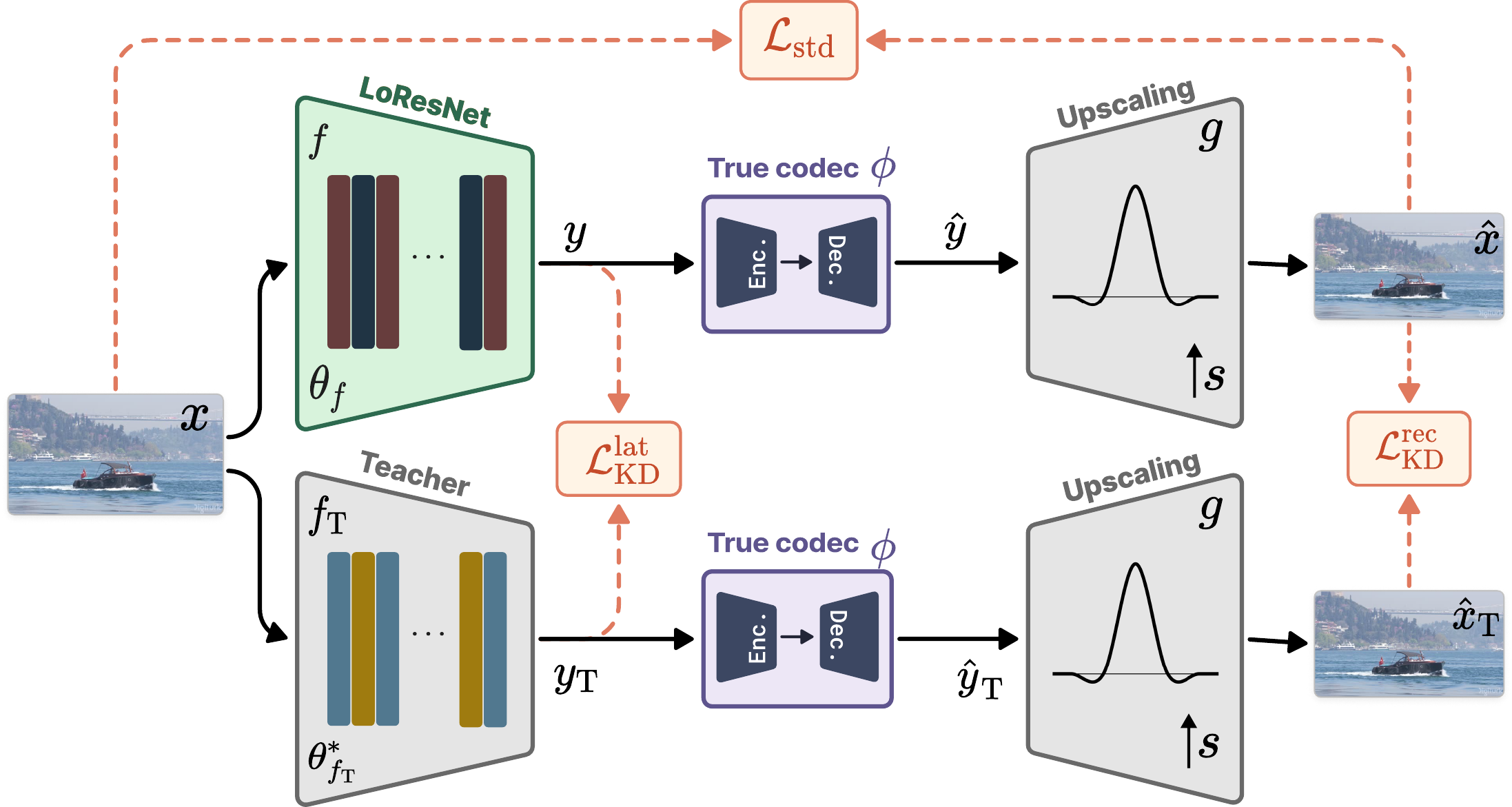}
  \caption{\textbf{Distillation training of LoResNet.} The learned downscaler
    $f$ is trained against a frozen teacher $f_{\mathrm{T}}$ using different
    distillation objectives, with a fixed upsampler $g$. Three losses are
    assessed: reconstruction $\mathcal{L}_{\mathrm{std}}$ ($x$ vs $\hat{x}$),
    latent $\mathcal{L}_{\mathrm{lat}}$ ($y$ vs $y_{\mathrm{T}}$), and output
    $\mathcal{L}_{\mathrm{rec}}$ ($\hat{x}$ vs $\hat{x}_{\mathrm{T}}$).
    Only $\theta_f$ is trainable; gray modules are frozen.}
  \vspace{-0.4cm}
  \label{fig:distillation}
\end{figure}

This motivates a different perspective: rather than proposing a single architecture,
we explore the compression--complexity trade-off directly. We introduce LoResNet, a
lightweight downscaler whose capacity is controlled by architectural parameters, and
sweep this design space to identify non-dominated configurations in the (FLOPs, BD-Rate\cite{bjontegaard2001calculation}) space,
extracting three operating points: \textit{fast}, \textit{medium}, and \textit{slow}.
Making such a sweep affordable is itself the challenge: we train a codec-aware teacher
once through the codec with a surrogate gradient~\cite{pesnel2025scaled}, then transfer
its knowledge by distilling in the latent (pre-codec) domain. This removes the codec
from student training, yielding exact gradients and fast exploration while preserving
the teacher's compression gains.

The main contributions of this work are:
(i) a lightweight downscaler architecture, LoResNet, paired with a standard fixed
bicubic upsampler to preserve compatibility with existing ABR clients;
(ii) a codec-aware latent-domain knowledge distillation strategy enabling
efficient training of multiple lightweight operating points;
(iii) a systematic complexity-performance exploration leading to three
deployment-ready models spanning different real-time constraints.

\section{Problem Formulation}
\label{sec:problem}

For a target scaling factor $s$, the ABR pipeline consists of a server-side
downscaler $f$, a standard codec $\phi$, and a client-side upscaler $g$:
\begin{equation}
    \hat{\boldsymbol{x}} =
    g(\phi(f(\boldsymbol{x}))).
\end{equation}

The optimal downscaler minimizes the end-to-end rate-distortion objective:
\begin{equation}
    \min_{f,g}
    D(\boldsymbol{x},g(\phi(f(\boldsymbol{x}))))
    +\lambda R(\phi(f(\boldsymbol{x}))).
\end{equation}

While jointly optimizing $f$ and $g$ can improve performance, it introduces a
non-standard client-side operator. We therefore preserve the existing ABR
pipeline by keeping a fixed bicubic upsampler such that $\hat{\boldsymbol{x}} =
    g_{\mathrm{bic}}(\hat{\boldsymbol{y}})$.

However, existing learned downscalers mainly focus on rate-distortion gains and
do not explicitly optimize the computational cost of the downscaling network for CPU inference. The problem
therefore becomes designing a lightweight learned downscaler that improves codec
efficiency while satisfying strict computational constraints:

\vspace{-0.3cm}

\begin{equation}
\begin{aligned}
\min_{\theta_f}\;&
D(\boldsymbol{x},
g_{\mathrm{bic}}(\phi(f(\boldsymbol{x};\theta_f))))
+\lambda R(\phi(f(\boldsymbol{x};\theta_f)))\\[-1mm]
&\hspace{1.5cm}\text{s.t.}\quad \mathrm{FLOPs}(f)\leq B .
\end{aligned}
\end{equation}

where $D$ is the distortion metric, $R$ the encoded bitrate,
$\lambda\geq0$ the rate-distortion trade-off parameter, and $\phi$ the codec.

\begin{figure*}[t]
  \centering
  \includegraphics[width=\linewidth]{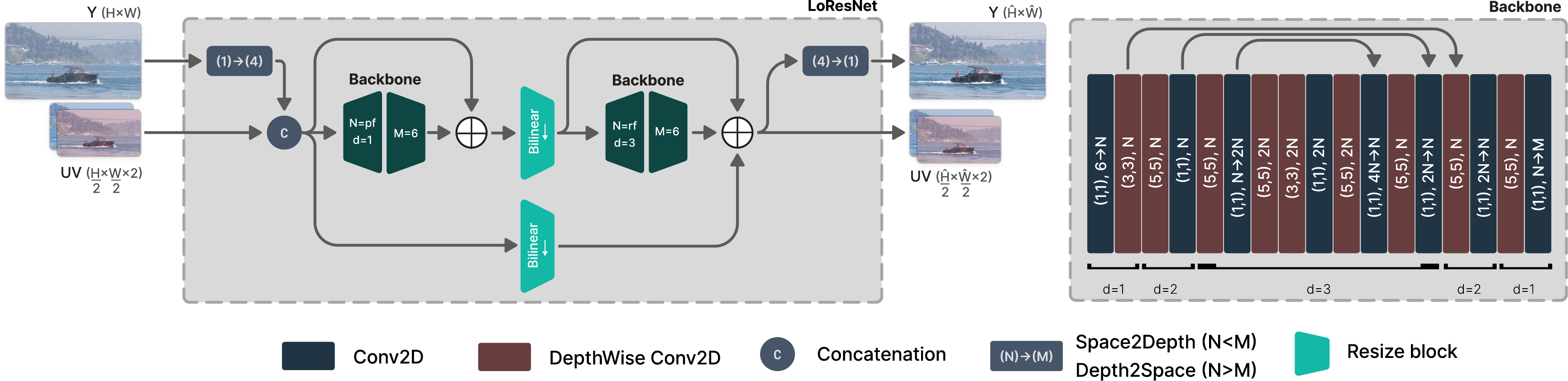}
  \caption{LoResNet architecture. Convolutions follow (kernel\_size),
  input $\rightarrow$ output channels. $(\textit{rf,pf})$ denotes restoration-filter/pre-filter parameters}
  \label{fig:Arch}
\end{figure*}

\section{The LoResNet Architecture}
\subsection{Backbone}
LoResNet builds on the lightweight architecture of Hu \textit{et
al.}~\cite{hu2024standard}, replacing standard convolutions with depthwise
separable ones~\cite{howard2017mobilenets}: factorizing a $D_K\times D_K$
convolution ($M{\to}N$ channels) into depthwise filtering plus a $1\times1$
projection cuts its cost from $HWD_K^2MN$ to $2HWM(D_K^2{+}N)$ FLOPs. This is
decisive here because the pre-resampling stage operates at full resolution,
where convolutions dominate the budget.



\subsection{YUV420 compatible architecture.} Unlike frameworks requiring explicit chroma
conversion~\cite{Chen2024, Google2024, CNN-CR} before and after model inference, LoResNet processes the 4:2:0
format used by ABR pipelines directly: a space-to-depth operation losslessly
aligns the luma plane with the chroma resolution, the concatenated YUV tensor is
resampled in the feature domain, the backbone then operates entirely at low
resolution, and a final depth-to-space restores the luma grid
(Fig.~\ref{fig:Arch}). This avoids redundant computation on chroma samples that
would otherwise be upsampled then discarded, keeps the entire network in the
format the encoder actually consumes, and avoids unnecessary system calls for chroma conversion.

\subsection{A width-parameterized family}

LoResNet defines a family of models by varying the widths of its two main
computational stages. The pre-resampling stage uses \textit{pf} filters
to extract full-resolution features before spatial reduction, while the
post-resampling stage uses \textit{rf} filters for the low-resolution
backbone. Each pair $(\textit{rf}, \textit{pf})$ defines one
operating point, characterized by its complexity measured in FLOPs.

The backbone depth is fixed to one stage before resampling and three stages
after resampling, providing sufficient receptive field while keeping the
pre-resampling cost limited.

\section{Codec-Aware Latent Distillation}
\label{sec:training}

To train LoResNet, we adopt a teacher-student knowledge
distillation~\cite{hinton2015distilling, gou2021knowledge} strategy (Fig.~\ref{fig:distillation}):
the rate-distortion behavior of a high-capacity codec-aware teacher is
transferred into lightweight students. As our task is continuous, distillation
is \emph{response-based}, regressing the teacher output in MSE rather than
matching softened logits \cite{hinton2015distilling}.

\subsection{Teacher network and training}
The teacher network $f_\te$ uses the ProgDownLite architecture~\cite{Chen2024},
optimized with the true codec $\phi$ in the loop via the SCALED surrogate
gradient~\cite{pesnel2025scaled}, an MSE-optimal oblique projection of the codec
Jacobian~\cite{pesnel2026projection}. It is trained with the rate-distortion objective:

\vspace{-0.1cm}

\begin{equation}
    \mathcal{L}_{\te}
    =
    \|\boldsymbol{x}-\boldsymbol{\hat{x}}_{\te}\|_2^2
    +
    \lambda\hat{\psi}(f_\te(\boldsymbol{x};\theta_\te)),
\end{equation}

where $\hat{\psi}$ is the differentiable rate proxy of~\cite{Google2024}.

\subsection{Student}
Each LoResNet variant is trained by distillation from the frozen teacher. The
student objective combines two complementary terms. The first one is the
standard reconstruction objective:
\vspace{-0.1cm}
\begin{equation}
    \mathcal{L}_{\std}
    =
    \|\boldsymbol{x}-\boldsymbol{\hat{x}}\|_2^2,
\end{equation}

\noindent which directly optimizes the final reconstruction quality. The second term $\mathcal{L}_{\kd}
$ transfers the knowledge learned by the teacher to the student.

The two objectives are combined as:

\begin{equation}
    \mathcal{L}_{\total}
    =
    (1-\alpha)\mathcal{L}_{\std}
    +
    \alpha\mathcal{L}_{\kd}.
    \label{eq:total_loss}
\end{equation}

The impact of $\alpha$ is evaluated in Table~\ref{tab:distillation_ablation}.
Increasing the contribution of the teacher objective consistently improves the
rate-distortion performance, leading to the choice $\alpha=1$.

\subsection{Distillation domain.}
A first possibility is to define the KD objective in the reconstruction domain:
\vspace{-0.1cm}
\begin{equation}
    \mathcal{L}_{\text{KD}}^{\rec}
    =
    \|\boldsymbol{\hat{x}}-\boldsymbol{\hat{x}}_\te\|_2^2,
\end{equation}

\noindent where $\boldsymbol{\hat{x}}$ and $\boldsymbol{\hat{x}}_\te$ correspond to the
complete downscale--encode--decode--upscale pipeline of the student and teacher,
respectively.

However, this objective transfers both the learned downscaling behavior and the
codec reconstruction effects. We therefore investigate a latent-domain
distillation objective:

\vspace{-0.3cm}

\begin{equation}
    \mathcal{L}^{\lat}_{\text{KD}}
    =
    \|\boldsymbol{y}-\boldsymbol{y}_\te\|_2^2,
    \quad
    \boldsymbol{y}=f(\boldsymbol{x};\boldsymbol{\theta}_f),
    \quad
    \boldsymbol{y}_\te=f_\te(\boldsymbol{x}).
\end{equation}

\noindent where the term latent denotes the downscaled representation $y$ that forms the codec input, not a transform-domain code.
This formulation directly transfers the representation learned by the
codec-aware teacher before compression. Moreover, since the codec is not part of
the loss, the student optimization uses exact gradients and does not require a
surrogate codec model.

We compare both formulations in Table~\ref{tab:distillation_ablation}. While
both domains provide similar PSNR improvements, latent-domain distillation
achieves better rate-distortion performance, motivating the choice
$\mathcal{L}_{\kd}=\mathcal{L}^{\lat}_{\kd}$. Reconstruction-domain supervision
only constrains the final reconstructed image and does not explicitly regulate
the latent representation produced by the student. As a consequence, the
student may reach a similar end-to-end reconstruction quality while producing
less codec-efficient latent representations, potentially increasing the bitrate required to 
encode $\boldsymbol{y}$. In contrast, latent-domain distillation directly
constrains the codec input representation, guiding the student toward a
latent space aligned with the teacher and better suited for compression.
Thus, the student optimization follows the objective:

\begin{equation}
  \mathcal{L}_{\text{total}}=\mathcal{L}_{\kd}^{\lat}
  =\|\boldsymbol{y}-\boldsymbol{y}_\te\|_2^2 
  \label{eq:loss_distillation}
\end{equation}

\begin{table}[t]
\centering
\caption{Complexity and CPU throughput of the three LoResNet operating points
compared with Lanczos-3 and ProgDownLite. FLOPs are reported per 1080p frame.
Throughput is measured in FP-32 and FP-16 without further inference optimization.}
\label{tab:runtime}
\renewcommand{\arraystretch}{1.3}
\setlength{\tabcolsep}{5pt}
\resizebox{\linewidth}{!}{%
\begin{tabular}{|l|c|c|c|r|rr|}
\hline
\multirow{2}{*}{\textbf{Model}} & \multirow{2}{*}{\textbf{Ratio}}
  & \multirow{2}{*}{\textbf{pf}} & \multirow{2}{*}{\textbf{rf}}
  & \multirow{2}{*}{\textbf{FLOPs@1080p}}
  & \multicolumn{2}{c|}{\textbf{fps@1080p}} \\
\cline{6-7}
  & & & & & \textbf{FP-32} & \textbf{FP-16} \\
\hline\hline
\multirow{3}{*}{Lanczos-3}
  & $1/2$ & --- & --- & 56.0\,M & \multicolumn{2}{c|}{601.9} \\
  & $1/3$ & --- & --- & 49.8\,M & \multicolumn{2}{c|}{724.9} \\
  & $1/4$ & --- & --- & 46.7\,M & \multicolumn{2}{c|}{987.4} \\
\hline
\multirow{3}{*}{ProgDownLite~\cite{Chen2024}}
  & $1/2$ & --- & --- & 596.8\,G & 16.1 & 30.3 \\
  & $1/3$ & --- & --- & 532.1\,G & 18.5 & 35.6 \\
  & $1/4$ & --- & --- & 509.3\,G & 19.6 & 38.1 \\
\hline
\multirow{3}{*}{LoResNet-\textit{fast}}
  & $1/2$ & 6  & 8  & 1.48\,G & 164.8 & 214.1 \\
  & $1/3$ & 6  & 16 & 1.68\,G & 183.0 & 242.7 \\
  & $1/4$ & 12 & 16 & 2.17\,G & 177.9 & 270.9 \\
\hline
\multirow{3}{*}{LoResNet-\textit{medium}}
  & $1/2$ & 6  & 24 & 4.73\,G & 123.3 & 170.9 \\
  & $1/3$ & 24 & 8  & 4.40\,G & 127.4 & 172.7 \\
  & $1/4$ & 24 & 16 & 4.62\,G & 127.1 & 177.8 \\
\hline
\multirow{3}{*}{LoResNet-\textit{slow}}
  & $1/2$ & 24 & 16 & 6.18\,G  & 95.7 & 152.9 \\
  & $1/3$ & 24 & 32 & 6.97\,G  & 98.9 & 152.1 \\
  & $1/4$ & 48 & 32 & 13.36\,G & 92.0 & 138.1 \\
\hline
\end{tabular}}
\end{table}

\begin{figure}[t]
    \centering
    \includegraphics[width=\linewidth]{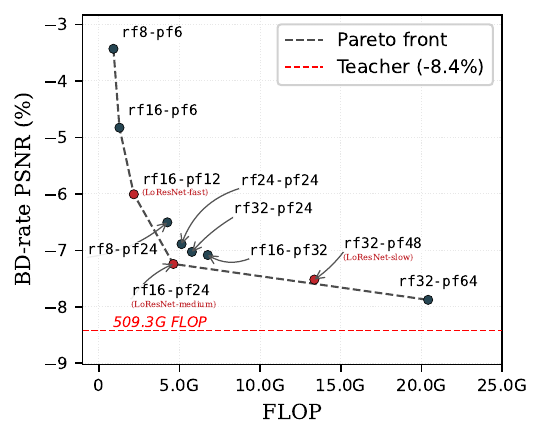}
    \vspace{-0.7cm}
    \caption{Design-space exploration ($s{=}1/4$, x264, Xiph+UVG): each point is
    a $(\textit{rf}, \textit{pf})$ configuration.}
    \vspace{-0.4cm}
    \label{fig:pareto}
\end{figure}

\begin{table*}[t]
    \centering
    \caption{BD-Rate (\%) vs.\ the Lanczos$\downarrow$/Bicubic$\uparrow$ anchor on
    Xiph+UVG at 1080p for various scale ratios and LoResNet configurations; lower is better.}
    \label{tab:filters_xiph_uvg}
    \renewcommand{\arraystretch}{1.3}
    \setlength{\tabcolsep}{4pt}
    \resizebox{\textwidth}{!}{%
    \begin{tabular}{|cl|cccc|cccc|cccc|}
    \hline
        \multirow{2}{*}{\textbf{Scale}} & \multirow{2}{*}{\textbf{Model}}
        & \multicolumn{4}{c|}{\textbf{x264 (H.264/AVC)}}
        & \multicolumn{4}{c|}{\textbf{x265 (H.265/HEVC)}}
        & \multicolumn{4}{c|}{\textbf{VVenC (H.266/VVC)}} \\
        \cline{3-14}
        & & PSNR & SSIM & VMAF\cite{vmaf2016} & \makecell{VMAF\\NEG\cite{li2020vmafneg}}
          & PSNR & SSIM & VMAF\cite{vmaf2016} & \makecell{VMAF\\NEG\cite{li2020vmafneg}}
          & PSNR & SSIM & VMAF\cite{vmaf2016} & \makecell{VMAF\\NEG\cite{li2020vmafneg}} \\
        \hline\hline
        \multirow{4}{*}{$1/2$}
        & ProgDownLite~\cite{Chen2024}+\cite{pesnel2025scaled} (teacher)
          & $-7.58$ & $-4.50$ & $-9.19$ & $-8.24$
          & $-4.87$ & $-3.94$ & $-9.24$ & $-7.54$
          & $-4.78$ & $-4.27$ & $-9.80$ & $-7.48$ \\
        & LoResNet-\textit{slow}
          & $-7.10$ & $-4.39$ & $-8.43$ & $-7.28$
          & $-4.49$ & $-3.10$ & $-8.12$ & $-6.49$
          & $-5.43$ & $-4.24$ & $-8.85$ & $-6.85$ \\
        & LoResNet-\textit{medium}
          & $-6.86$ & $-4.38$ & $-8.36$ & $-7.21$
          & $-4.40$ & $-2.61$ & $-7.70$ & $-6.05$
          & $-4.92$ & $-4.07$ & $-8.49$ & $-6.49$ \\
        & LoResNet-\textit{fast}
          & $-6.36$ & $-4.09$ & $-7.38$ & $-6.12$
          & $-3.24$ & $-2.57$ & $-7.13$ & $-5.66$
          & $-3.88$ & $-3.88$ & $-8.09$ & $-6.11$ \\
        \hline
        \multirow{4}{*}{$1/3$}
        & ProgDownLite~\cite{Chen2024}+\cite{pesnel2025scaled} (teacher)
          & $-8.84$ & $-5.89$ & $-13.18$ & $-12.35$
          & $-7.45$ & $-4.24$ & $-13.69$ & $-12.62$
          & $-6.94$ & $-3.12$ & $-12.00$ & $-10.86$ \\
        & LoResNet-\textit{slow}
          & $-8.77$ & $-6.10$ & $-13.26$ & $-12.21$
          & $-7.22$ & $-5.10$ & $-13.41$ & $-12.62$
          & $-7.45$ & $-6.36$ & $-13.11$ & $-11.55$ \\
        & LoResNet-\textit{medium}
          & $-8.40$ & $-6.10$ & $-13.15$ & $-12.08$
          & $-6.86$ & $-4.90$ & $-13.46$ & $-12.12$
          & $-7.52$ & $-4.74$ & $-13.27$ & $-11.63$ \\
        & LoResNet-\textit{fast}
          & $-6.08$ & $-5.27$ & $-11.62$ & $-10.24$
          & $-6.68$ & $-5.16$ & $-11.88$ & $-10.51$
          & $-7.35$ & $-4.61$ & $-11.62$ & $-10.40$ \\
        \hline
        \multirow{4}{*}{$1/4$}
        & ProgDownLite~\cite{Chen2024}+\cite{pesnel2025scaled} (teacher)
          & $-8.42$ & $-9.68$ & $-18.30$ & $-16.74$
          & $-7.15$ & $-7.37$ & $-17.04$ & $-15.81$
          & $-7.50$ & $-8.49$ & $-19.52$ & $-17.53$ \\
        & LoResNet-\textit{slow}
          & $-7.43$ & $-9.15$ & $-17.08$ & $-15.36$
          & $-6.44$ & $-6.90$ & $-15.66$ & $-14.27$
          & $-6.71$ & $-8.81$ & $-18.45$ & $-16.33$ \\
        & LoResNet-\textit{medium}
          & $-7.16$ & $-8.90$ & $-16.28$ & $-14.43$
          & $-5.81$ & $-6.98$ & $-14.90$ & $-13.45$
          & $-6.12$ & $-8.94$ & $-17.82$ & $-15.69$ \\
        & LoResNet-\textit{fast}
          & $-5.92$ & $-8.50$ & $-15.22$ & $-13.31$
          & $-5.43$ & $-6.69$ & $-13.80$ & $-12.11$
          & $-6.07$ & $-8.78$ & $-17.27$ & $-14.91$ \\
        \hline
    \end{tabular}}
    \vspace{-0.4cm}
\end{table*}

\section{Experiments}
\label{sec:exp}
\subsection{Setup} We evaluate the downscaler performance on x264~\cite{x264} (H.264/AVC),
x265~\cite{x265} (H.265/HEVC) and VVenC~\cite{vvenc} (H.266/VVC).
All models train for 100 epochs with Adam~\cite{Adam}
($\eta{=}10^{-4}$, $\beta{=}(0.9,0.999)$), one model per (QP, $s$), on the
sandwiched-compression dataset~\cite{Google2024} (256$\times$256, 10-frame,
YUV~4:4:4 clips). For the teacher, chroma is bilinearly down- then bicubically
up-sampled to emulate 4:2:0 degradation; for LoResNet, data are converted to
native 4:2:0, and the teacher latents $\boldsymbol{y}_\te$ are converted to 4:2:0
before \eqref{eq:loss_distillation} (likewise $\boldsymbol{\hat{x}}_\te$ for the
reconstruction-domain comparison), then pre-computed once. For inference, we use 31 sequences from Xiph and UVG \cite{UVG} dataset, all in 1920$\times$1080 resolution.

We first downscale the content at various scale ratios $s\in\{1/2,1/3,1/4\}$. Then we encode/decode the content, with CQP for rate control, and QP ranging from 17 to 47, with \textit{medium} preset. We finally upsample back the content to source resolution using bicubic interpolation. 
BD-Rate is computed against the \textit{Lanczos}$\downarrow$\textit{Bicubic}$\uparrow$ anchor. 

We sweep the pre- and restoration-filter widths across various configurations, associated with various complexity trade-offs. Every variant uses the
identical teacher and training conditions. The sweep is run once on x264 for every $s\in\{1/2,1/3,1/4\}$.
The three retained configurations are then re-trained and evaluated
on all codecs and ratios, without re-selection per codec. They are
selected from the non-dominated configurations for x264 and serve as
near-optimal operating points for other codecs, a deliberate trade-off
for a single, deployment-simple family.

We report the computational footprint in
FLOPs - i.e., the number of executed floating point operations to process 1 frame. We also
measure the actual inference throughput at $1920{\times}1080$ resolution using
OpenVINO \cite{openvino} with both FP-32 and FP-16 precision on an AMD EPYC 9555 CPU, with DDR5 memory. The
evaluation uses a standard inference pipeline without further optimizations.

\subsection{Model throughput}

From the non-dominated configurations in Fig.~\ref{fig:pareto}, we extract 3 operating points. All the specific configurations are listed on Table~\ref{tab:runtime}:
LoResNet-\textit{fast},
LoResNet-\textit{medium},
and LoResNet-\textit{slow}, corresponding to three complexity/quality trade-offs. All configurations run in real time, with a throughput speedup ranging from 6$\times$ to 10$\times$ over ProgDownLite, and FLOPs reduction ranging from 96$\times$ to 403$\times$. This gap between FLOPs reduction and speedup emphasizes the memory-bounded nature of \textit{depthwise} convolution, opening the door for further speedup increases.

\subsection{Coding efficiency}
Table~\ref{tab:filters_xiph_uvg} reports BD-Rate against the
Lanczos$\downarrow$/Bicubic$\uparrow$ anchor. Across all reported codecs and
ratios, the three operating points consistently save bitrate over the anchor,
with gains generally increasing with
capacity (\textit{medium} and \textit{slow} closely matched at finer ratios).

The \textit{slow} point closes most of the gap to the teacher: at $s{=}1/3$ on
x264 it reaches $-8.77\%$ BD-Rate in PSNR against the teacher's $-8.84\%$, and
even slightly exceeds it perceptually ($-13.26\%$ vs.\ $-13.18\%$ in VMAF). The
savings also increase as downscaling becomes more aggressive: VMAF gains rise
from $-8.43\%$ at $s{=}1/2$ to $-17.08\%$ at $s{=}1/4$ (x264, \textit{slow}) - and
persist across codec generations: on VVenC the PSNR margin narrows ($-6.71\%$ at
$s{=}1/4$) while perceptual savings stay large ($-18.45\%$ VMAF). Even the
\textit{fast} point, at 1.48\,GFLOPs, retains clear gains (e.g.\ $-15.22\%$ VMAF
at $s{=}1/4$ on x264), making it a practical default for CPU-bound live
pipelines. We notice that for VVenC the teacher no longer acts as a ceiling: several LoResNet points
match or slightly exceed it. This may stem from a sub-optimal hyper-parameter
setting for the VVC teacher, or from a different rate--distortion landscape that
happens to favor the student's operating point. Either way, it is an
interesting result, showing that the distilled students may not be strictly
upper-bounded by their teacher.
\begin{table}[t]
\centering
\caption{Ablation of the distillation strategy
($s{=}1/2$, x264, LoResNet-\textit{medium}, Xiph+UVG).
BD-Rate (\%) vs.\ the Lanczos$\downarrow$/Bicubic$\uparrow$ anchor; lower is better.}
\label{tab:distillation_ablation}
\renewcommand{\arraystretch}{1.3}
\setlength{\tabcolsep}{5pt}
\resizebox{\linewidth}{!}{%
\begin{tabular}{|l|c|cccc|}
\hline
\textbf{KD domain} & $\boldsymbol{\alpha}$
& \textbf{PSNR} & \textbf{SSIM} & \textbf{VMAF} & \textbf{VMAF-neg} \\
\hline\hline
None ($\mathcal{L}_\total{=}\mathcal{L}_\std$)                       & $0$   & $-1.07$ & $-0.84$ & $-4.87$ & $-3.51$ \\
$\mathcal{L}_\total{=}\mathcal{L}_\kd^\rec$                          & $1$   & $-6.50$ & $-3.43$ & $-3.81$ & $-3.69$ \\
$\mathcal{L}_\total{=}0.5\mathcal{L}_\kd^\lat{+}0.5\mathcal{L}_\std$ & $0.5$ & $-3.58$ & $-2.74$ & $-6.17$ & $-4.84$ \\
\hline
$\mathcal{L}_\total{=}\mathcal{L}_\kd^\lat$                          & $1$   & $\mathbf{-6.86}$ & $\mathbf{-4.38}$ & $\mathbf{-8.36}$ & $\mathbf{-7.21}$ \\
\hline
\end{tabular}}
\vspace{-0.4cm}
\end{table}

\section{Conclusion}
We presented LoResNet, a family of lightweight 4:2:0 downscalers paired with a
fixed bicubic upsampler, spanning an order of magnitude in complexity through a
\textit{fast}--\textit{medium}--\textit{slow} operating range. The enabler is
latent-domain distillation: codec-awareness is learned once by a surrogate-gradient
teacher and transferred to every variant by a codec-free, exact-gradient objective,
which is what makes the width sweep affordable. All three points run in real time
on CPU using 96$\times$ to 403$\times$ fewer FLOPs than the teacher, a
6-10$\times$ throughput speedup, while delivering consistent BD-Rate gains over
Lanczos across x264, x265, and VVenC, up to $-8.77\%$ in PSNR and $-18.45\%$ in
VMAF. Almost each variant is bounded by its teacher, and one model is trained per
(QP, ratio); QP/scale conditioning and perceptual distillation are natural next
steps toward a single deployable model.

\newpage
\bibliographystyle{IEEEtran}
\bibliography{refs}

\end{document}